\documentclass[conference]{IEEEtran}
\IEEEoverridecommandlockouts
\usepackage{cite}
\usepackage{amsmath,amssymb,amsfonts,amsthm}
\usepackage{graphicx}
\usepackage{pgfplots}
\pgfplotsset{compat=1.17}
\usepackage{xcolor}
\usepackage{bm}

\newtheorem{lemma}{Lemma}
\newtheorem{proposition}{Proposition}
\newtheorem{theorem}{Theorem}

\theoremstyle{remark}

\newcommand{\sinc}{\operatorname{sinc}}
\newcommand{\Si}{\operatorname{Si}}
\newcommand{\Ds}{D_{\mathrm{s}}}

\begin{document}

\title{How Many RF Chains Are Needed for Near-Field Beamfocusing? Beam Depth Analysis of Array-of-Subarray Architectures}

\author{\IEEEauthorblockN{\"Ozlem Tu\u{g}fe Demir\thanks{The work by \"O. T. Demir was supported by the BAGEP Award of the Science Academy with funding supplied by \"Ozg\"ul ve Arma\u{g}an \c{C}a\u{g}layan Vakf\i. The author acknowledges the use of the AI assistants Claude (Anthropic) and ChatGPT (GPT-6.2, OpenAI) for checking the derivations, developing the simulation code, and improving the presentation of the paper.
}}
\IEEEauthorblockA{Department of Electrical and Electronics Engineering, Bilkent University, Ankara, T\"urkiye \\
Email: ozlemtugfedemir@bilkent.edu.tr}
}

\maketitle

\begin{abstract}
Extremely large aperture arrays operating in the near-field regime enable beamfocusing in both angle and distance. However, near-field beamfocusing studies often assume fully digital architectures with one radio-frequency (RF) chain per antenna, which is prohibitive for large arrays due to the hardware cost and power consumption. This paper considers array-of-subarray architectures, where the antennas of each subarray share one RF chain and transmit identical signals, as in industrial large-array implementations. We show that sharing an RF chain introduces a sinc-shaped amplitude taper over the aperture, since each subarray sees the user equipment from a different local angle. Then, we derive closed-form expressions for the focal gain loss, the focal shift, and the beam depth inflation as functions of the number of RF chains, the aperture, and the focal distance. The analysis reveals that the number of RF chains needed for a given focusing performance grows with the square of the aperture and decreases inversely with the focal distance. Numerical results show that a 256-antenna array at 7.5\,GHz needs only 32 RF chains to focus at 40\,m with at most 1\,dB focal gain loss and 10\% beam depth inflation.
\end{abstract}


\vspace{-2mm}
\section{Introduction}

Extremely large aperture arrays (ELAAs) are envisioned for future wireless networks, and their large apertures move many users into the radiative near-field of the base station (BS) \cite{BjornsonPrimer}. In this regime, the array can focus the energy on a point in both angle and distance, which is called beamfocusing \cite{Zhang2022BeamFocusing}. The beam depth (BD), i.e., the range interval around the focal point where the gain is within 3\,dB of its maximum, is finite only when the focal distance is below a fraction of the Rayleigh distance \cite{Kosasih2024}.

However, in practice, the existing beam depth results assume fully digital arrays, where each antenna element has its own radio-frequency (RF) chain. This is not feasible for ELAAs with hundreds or thousands of elements due to the hardware cost and power consumption. Hybrid architectures reduce the number of RF chains by using analog phase shifters \cite{SohrabiYu2016}. In industrial active antenna systems, an even simpler approach is used: adjacent elements are grouped into subarrays that are fed by the same RF chain through a passive network and, hence, radiate identical signals \cite{astely2022meeting}. The beam depth of such array-of-subarray architectures has not been characterized, and it is not known how many RF chains are needed to preserve the focusing resolution of the fully digital array.

To the best of the author's knowledge, this paper is the first work that analyzes the near-field beam depth of array-of-subarray architectures with identical signals within each subarray. First, we derive the gain along the focal direction and show that sharing an RF chain introduces a sinc taper over the aperture, since each subarray sees the user from a different local angle. Then, we quantify the resulting focal gain loss in closed form and obtain a universal form of the gain, which depends on the array parameters and the focal distance only through normalized distances. Based on this form, we derive the focal shift and the beam depth inflation, which both decrease quadratically with the number of RF chains. Finally, we numerically determine the minimum number of RF chains that preserves the focusing performance of the fully digital array, and we show that it scales with the square of the aperture divided by the focal distance, as predicted by the analysis.

\vspace{-1mm}
\section{System Model}
\vspace{-1mm}

We consider a BS equipped with a uniform linear array (ULA) of $N$ isotropic elements with spacing $d$ along the $y$-axis, centered at the origin, which results in the aperture length $D=Nd$. The $n$th element is at the position $\delta_n d$, where $\delta_n = n-\frac{N+1}{2}$. A single-antenna user equipment (UE) is located at distance $r$ and angle $\theta$, and the wavelength is $\lambda$ with $k_0=2\pi/\lambda$. Under line-of-sight (LOS) propagation, the distance between the $n$th element and the UE is $r_n(r,\theta) = \sqrt{r^2 + \delta_n^2 d^2 - 2 r \delta_n d \sin\theta}$ and the array response vector is $\mathbf{a}(r,\theta) = [e^{-jk_0 r_1(r,\theta)},\ldots,e^{-jk_0 r_N(r,\theta)}]^{\mathsf{T}}$, since the amplitude variations are negligible in the radiative near-field \cite{BjornsonPrimer}. In the Fresnel region, the second-order Taylor expansion gives \cite{CuiDai2022,Kosasih2024}
\vspace{-2mm}
\begin{equation}\label{eq:fresnel}
r_n(r,\theta) \approx r - \delta_n d \sin\theta + \frac{\delta_n^2 d^2 \cos^2\theta}{2r}.\vspace{-1mm}
\end{equation}
The BS has $K$ RF chains, and each RF chain feeds a subarray of $M=N/K$ adjacent elements, which results in the subarray aperture $\Ds=Md=D/K$. The fully digital array is the special case $K=N$. The $m$th element of the $k$th subarray (i.e., $n=(k-1)M+m$) is at $\delta_n d = p_k + \ell_m d$, where
\vspace{-2mm}
\begin{equation}\label{eq:pk}
p_k = \left(k-\frac{K+1}{2}\right) \Ds, \quad \ell_m = m-\frac{M+1}{2},
\end{equation}
are the subarray center and the offset inside the subarray, respectively. Since all elements of a subarray radiate the same signal, the precoding vector is $\mathbf{w} = \frac{1}{\sqrt{N}}\mathbf{u}\otimes\mathbf{1}_M$, where $\mathbf{u}\in\mathbb{C}^K$ contains the unit-modulus RF chain weights. To focus on the point $(r_0,\theta_0)$, each RF chain compensates the phase of the distance from its subarray center, i.e.,
\begin{equation}\label{eq:rfweights}
[\mathbf{u}]_k = e^{jk_0 \bar{r}_k}, \quad \bar{r}_k=\sqrt{r_0^2 + p_k^2 - 2 r_0 p_k \sin\theta_0},
\end{equation}
which reduces to the matched-filter beamfocusing \cite{Zhang2022BeamFocusing} when $K=N$.

We measure the focusing behavior by the normalized gain $G(r,\theta) = \frac{1}{\sqrt{N}}|\mathbf{a}^{\mathsf{T}}(r,\theta)\mathbf{w}| \in[0,1]$. The BD is $\mathrm{BD}=r_{\max}-r_{\min}$, where $[r_{\min},r_{\max}]$ is the set of $r$ with $G(r,\theta_0)\geq \max_{r'} G(r',\theta_0)/\sqrt{2}$. We use $\sinc(x)=\sin(\pi x)/(\pi x)$, $f(u)=\sin(u)/u$, the sine integral $\Si(x)=\int_0^x \frac{\sin t}{t}dt$, the Fresnel integrals $C(x)$ and $S(x)$, and the normalization distance $R = D^2\cos^2\theta_0/(2\lambda) = r_{\mathrm{RD}}\cos^2\theta_0/4$, where $r_{\mathrm{RD}}=2D^2/\lambda$ is the Rayleigh distance.

\vspace{-2mm}

\section{Beam Depth Analysis of Array-of-Subarrays}

In this section, we analyze how sharing an RF chain among the elements of a subarray affects beamfocusing. First, we derive the gain along the focal direction in Section~\ref{sec:gain} and show that each subarray contributes through its static pattern evaluated at a local angle. Based on this result, we quantify the focal gain loss in Section~\ref{sec:loss}. Then, we write the gain in a universal form in Section~\ref{sec:universal}, which we use to derive the focal shift and the beam depth of the array-of-subarray architecture in Section~\ref{sec:bd}. 

\vspace{-2mm}
\subsection{Gain Along the Focal Direction}\label{sec:gain}

Each subarray sees the UE from a different angle. For the UE at $(r,\theta_0)$, the distance from the $k$th subarray center is $\rho_k=\sqrt{r^2+p_k^2-2rp_k\sin\theta_0}\approx r-p_k\sin\theta_0$, and the local angle $\theta_k$ of the UE seen from this center satisfies
\begin{equation}\label{eq:localangle}
\sin\theta_k=\frac{r\sin\theta_0-p_k}{\rho_k}\approx\sin\theta_0-\frac{p_k\cos^2\theta_0}{r},
\end{equation}
where we kept the first-order terms in $p_k/r$ and used $1-\sin^2\theta_0=\cos^2\theta_0$. We define the normalized local angle $x_k=d\sin\theta_k/\lambda$. Defining the angle variable $u_0=\pi\Ds\sin\theta_0/\lambda$, by \eqref{eq:localangle}, we have
\begin{equation}\label{eq:xk}
Mx_k=\frac{\Ds\sin\theta_k}{\lambda}\approx\frac{u_0}{\pi}-\frac{\Ds\, p_k\cos^2\theta_0}{\lambda r}.
\end{equation}
Note that $Mx_k=u_0/\pi$ for a subarray at the array center.

\begin{lemma}\label{lem:gain}
Under \eqref{eq:fresnel}, if $\pi \Ds^2\cos^2\theta_0/(4\lambda r)\ll 1$, $M\gg 1$, and $|Mx_k|<1$ for all $k$, the gain along the focal direction is
\begin{equation}\label{eq:lemma1}
G(r,\theta_0) \approx \left|\frac{1}{K}\sum_{k=1}^{K} \sinc(Mx_k)\, e^{j\frac{\pi\cos^2\theta_0}{\lambda} p_k^2\left(\frac{1}{r_0}-\frac{1}{r}\right)}\right|,
\end{equation}
where $Mx_k$ is given in \eqref{eq:xk}.
\end{lemma}
\begin{IEEEproof}
Since $[\mathbf{w}]_n=[\mathbf{u}]_k/\sqrt{N}$ for $n=(k-1)M+m$, we have
\begin{equation}\label{eq:double}
G(r,\theta_0)=\frac{1}{N}\left|\sum_{k=1}^{K}\sum_{m=1}^{M}e^{jk_0(\bar r_k-r_n(r,\theta_0))}\right|.
\end{equation}
Let $c=\cos^2\theta_0$ and $s_0=\sin\theta_0$. By \eqref{eq:fresnel} with $\delta_nd=p_k+\ell_md$, we have
\begin{align}
\bar r_k&\approx r_0-p_ks_0+\frac{p_k^2c}{2r_0},\\
r_n(r,\theta_0)&\approx r-(p_k+\ell_md)s_0+\frac{(p_k+\ell_md)^2c}{2r}.
\end{align}
The terms $p_ks_0$ cancel and, apart from the common phase $k_0(r_0-r)$, we obtain
\begin{align}
k_0\big(\bar r_k-r_n\big)\approx\ &\frac{\pi c}{\lambda}p_k^2\left(\frac{1}{r_0}-\frac{1}{r}\right)\notag\\
&-\frac{\pi c\,\ell_m^2d^2}{\lambda r}+2\pi x_k\ell_m, \label{eq:phase}
\end{align}
where $x_k=\frac{d}{\lambda}(s_0-\frac{p_kc}{r})$ is given in \eqref{eq:xk}. Since $|\ell_md|<\Ds/2$, the second term is below $\pi \Ds^2c/(4\lambda r)$ and is neglected. Then, with $q=e^{j2\pi x_k}$ and $\ell_m=m-\frac{M+1}{2}$, the geometric series gives the Dirichlet kernel
\begin{align}
\sum_{m=1}^{M}e^{j2\pi x_k\ell_m}&=q^{-\frac{M+1}{2}}\,\frac{q(q^M-1)}{q-1}=\frac{q^{M/2}-q^{-M/2}}{q^{1/2}-q^{-1/2}}\notag\\
&=\frac{\sin(\pi Mx_k)}{\sin(\pi x_k)}\notag\\
&=M\sinc(Mx_k)\,\frac{\pi x_k}{\sin(\pi x_k)}. \label{eq:dirichlet}
\end{align}
Since $|Mx_k|<1$, we have $|\pi x_k|<\pi/M$ and, hence, $\pi x_k/\sin(\pi x_k)\approx1$ for $M\gg1$. Finally, dividing by $N=KM$ gives \eqref{eq:lemma1}.
\end{IEEEproof}

Lemma~\ref{lem:gain} reveals the two effects of sharing an RF chain. The exponential term is the focusing phase sampled at the subarray centers, while the sinc term is the static broadside pattern of the $k$th subarray at its local angle $\theta_k$. Hence, the edge subarrays are misaligned with the UE and contribute less to the focused beam, which effectively shortens the aperture. Since the first nulls of $\sinc(Mx_k)$ are at $Mx_k=\pm1$, the condition $|Mx_k|<1$ in Lemma~\ref{lem:gain} means that the UE is inside the main lobe of every subarray pattern. For $M=1$, the Dirichlet kernel in \eqref{eq:dirichlet} equals one and \eqref{eq:double} reduces to the chirp sum of the fully digital array \cite{CuiDai2022}.

\subsection{Focal Gain Loss}\label{sec:loss}

\begin{proposition}\label{prop:loss}
When $K$ is large enough for the sum in \eqref{eq:lemma1} to be approximated by an integral, the focal gain is
\begin{equation}\label{eq:eta}
G(r_0,\theta_0)\approx \eta(u_0,z_0), \quad \eta(u,z)=\frac{\Si(u+z)-\Si(u-z)}{2z},
\end{equation}
where $z_0 = \pi D \Ds\cos^2\theta_0/(2\lambda r_0) = \pi R/(K r_0)$.
\end{proposition}
\begin{IEEEproof}
At $r=r_0$, the exponential term in \eqref{eq:lemma1} is one. Since the $p_k$ form a uniform grid with the spacing $\Ds=D/K$ over the aperture, the sum is a Riemann sum, and we replace $\frac{1}{K}\sum_k$ by $\frac{1}{2}\int_{-1}^{1}ds$ with $p=\frac{D}{2}s$. Since $\frac{\Ds p\cos^2\theta_0}{\lambda r_0}=\frac{D}{K}\cdot\frac{Ds}{2}\cdot\frac{\cos^2\theta_0}{\lambda r_0}=\frac{z_0s}{\pi}$ and $\sinc(x)=f(\pi x)$, we obtain
\begin{equation}\label{eq:etaint}
G(r_0,\theta_0)\approx\frac{1}{2}\int_{-1}^{1}f(u_0-z_0s)\,ds=\frac{1}{2z_0}\int_{u_0-z_0}^{u_0+z_0}\frac{\sin t}{t}\,dt,
\end{equation}
where we used the change of variable $t=u_0-z_0s$. Finally, $D\Ds=D^2/K$ gives $z_0=\pi R/(Kr_0)$.
\end{IEEEproof}

 By writing $\eta(u_0,z_0)=\eta(u_0,0)\cdot\eta(u_0,z_0)/\eta(u_0,0)$, where $\eta(u_0,0)=\Si'(u_0)=\sin(u_0)/u_0$, the focal gain is the product of the far-field subarray pattern loss, which does not depend on the focal distance, and the near-field taper loss, which vanishes when $r_0\to\infty$. The latter is quantified in Section~\ref{sec:bd}.

For a broadside UE, \eqref{eq:eta} reduces to $\eta(0,z_0)=\Si(z_0)/z_0$, since $\Si(-z)=-\Si(z)$. Let $z_L$ denote the solution of $\Si(z_L)/z_L=10^{-L/20}$, i.e., the broadside focal gain loss is $L$\,dB when $z_0=z_L$ (e.g., $z_1\approx 1.443$).

\vspace{-2mm}
\subsection{Universal Form of the Gain}\label{sec:universal}

We normalize the distance as $\xi=R/r$ and $\xi_0=R/r_0$, and we let $\Delta=\xi_0-\xi$.

\begin{theorem}\label{thm:universal}
Under the conditions of Lemma~\ref{lem:gain} and Proposition~\ref{prop:loss}, the gain along the focal direction is
\begin{equation}\label{eq:universal}
G(r,\theta_0) \approx \left|\frac{1}{2}\int_{-1}^{1}\sinc\!\left(\frac{u_0}{\pi}-\frac{\xi s}{K}\right) e^{j\frac{\pi}{2}\Delta s^2}\,ds\right|.
\end{equation}
\end{theorem}
\begin{IEEEproof}
With $p=\frac{D}{2}s$, the second term in \eqref{eq:xk} becomes $\xi s/K$ as in the proof of Proposition~\ref{prop:loss} (with $r$ instead of $r_0$), and the focusing phase in \eqref{eq:lemma1} becomes
\begin{equation}
\frac{\pi\cos^2\theta_0}{\lambda}p^2\Big(\frac{1}{r_0}-\frac{1}{r}\Big)=\frac{\pi}{2}s^2R\Big(\frac{1}{r_0}-\frac{1}{r}\Big)=\frac{\pi}{2}\Delta s^2.
\end{equation} Inserting these into the integral approximation of \eqref{eq:lemma1} gives \eqref{eq:universal}.
\end{IEEEproof}

The gain depends on the array parameters and the focal distance only through $\xi_0$, $\xi$, and $u_0$, while $K$ enters through the width of the sinc taper. In the fully digital case (i.e., $M=1$), each element forms its own subarray and the Dirichlet kernel in \eqref{eq:dirichlet} equals one, so there is no taper and $G\approx|H(\Delta)|$, where $H(\Delta)=\int_0^1e^{j\frac{\pi}{2}\Delta s^2}ds$. For $\Delta>0$, the change of variable $t=s\sqrt{\Delta}$ gives
\begin{equation}
H(\Delta)=\frac{1}{\sqrt{\Delta}}\int_0^{\sqrt{\Delta}}e^{j\frac{\pi}{2}t^2}dt=\frac{C(\sqrt{\Delta})+jS(\sqrt{\Delta})}{\sqrt{\Delta}},
\end{equation}
and $H(-\Delta)=H^*(\Delta)$. Hence, $|H(\Delta)|=|C(\sqrt{|\Delta|})+jS(\sqrt{|\Delta|})|/\sqrt{|\Delta|}$, which is even in $\Delta$ with the maximum $|H(0)|=1$. Let $\beta\approx 1.318$ denote the solution of $|C(\beta)+jS(\beta)|=\beta/\sqrt{2}$. Then, the 3\,dB points are $|\Delta|=\beta^2$, i.e., $r_{\min}=R/(\xi_0+\beta^2)$ and $r_{\max}=R/(\xi_0-\beta^2)$. Hence, $\mathrm{BD}_{\mathrm{FD}}=R(\frac{1}{\xi_0-\beta^2}-\frac{1}{\xi_0+\beta^2})=\frac{2R\beta^2}{\xi_0^2-\beta^4}$, and by inserting $\xi_0=R/r_0$ and dividing the numerator and the denominator by $\beta^4$, we recover the fully digital beam depth \cite{CuiDai2022,Kosasih2024}
\begin{equation}\label{eq:BDFD}
\mathrm{BD}_{\mathrm{FD}} = \frac{2r_0^2 r_{\mathrm{DF}}}{r_{\mathrm{DF}}^2-r_0^2}, \quad r_{\mathrm{DF}}=\frac{R}{\beta^2}=\frac{D^2\cos^2\theta_0}{2\beta^2\lambda},
\end{equation}
for $r_0<r_{\mathrm{DF}}$, and $\mathrm{BD}_{\mathrm{FD}}=\infty$ otherwise.

\subsection{Beam Depth of Array-of-Subarrays}\label{sec:bd}

When the focal gain loss is small (i.e., $z_0\lesssim z_1$), the sinc taper in \eqref{eq:universal} varies slowly over the aperture. Since $\sinc(x)=f(\pi x)$, the second-order Taylor expansion of the taper around $u_0$ is
\begin{align}
\sinc\Big(\frac{u_0}{\pi}-\frac{\xi s}{K}\Big)&=f\Big(u_0-\frac{\pi\xi s}{K}\Big)\notag\\
&\approx f(u_0)-f'(u_0)\frac{\pi\xi s}{K}+\frac{f''(u_0)}{2}\cdot\frac{\pi^2\xi^2s^2}{K^2}.
\end{align}
The linear term is odd in $s$ and vanishes in \eqref{eq:universal}, since the chirp is even in $s$. Let
\begin{equation}\label{eq:kappa}
\kappa(u)=-\frac{f''(u)}{6f(u)}=\frac{1}{6}\left(1+\frac{2\cot u}{u}-\frac{2}{u^2}\right),
\end{equation}
which follows from differentiating $f(u)=\sin(u)/u$ twice and satisfies $\kappa(0)=1/18$. Then, the taper becomes $f(u_0)(1-c(\xi)s^2)$, where
\begin{equation}\label{eq:c}
c(\xi)=\frac{3\pi^2\kappa(u_0)\,\xi^2}{K^2},
\end{equation}
which is $c(\xi)=\pi^2\xi^2/(6K^2)$ for a broadside UE. Hence, sharing an RF chain acts as a parabolic amplitude weight over the aperture, which is one at the center and $1-c(\xi)$ at the edges. Inserting this weight into \eqref{eq:universal} gives
\begin{align}
G&\approx f(u_0)\left|\int_0^1\!\big(1-c(\xi)s^2\big)e^{j\frac{\pi}{2}\Delta s^2}ds\right|\notag\\
&=f(u_0)\,|H(\Delta)-c(\xi)H_2(\Delta)|,
\end{align}
where integration by parts gives
\begin{equation}
H_2(\Delta)=\int_0^1s^2e^{j\frac{\pi}{2}\Delta s^2}ds=\frac{e^{j\frac{\pi}{2}\Delta}-H(\Delta)}{j\pi\Delta}.
\end{equation}
Taking $H(\Delta)$ out of the absolute value and using $|1-x|\approx1-\mathrm{Re}\{x\}$ for small $x$, we obtain
\begin{equation}\label{eq:Gtaper}
G\approx f(u_0)\,|H(\Delta)|\Big(1-\frac{c(\xi)}{3}\,g(\Delta)\Big),
\end{equation}
where $g(\Delta)=3\,\mathrm{Re}\{H_2(\Delta)/H(\Delta)\}$. At $\Delta=0$, we have $H=1$ and $H_2=\frac{1}{3}$, so $g(0)=1$ and the loss factor $1-c/3$ is the average of the weight $1-cs^2$. Since $c(\xi_0)/3=\pi^2\kappa(u_0)\xi_0^2/K^2=\kappa(u_0)z_0^2$, the focal gain is $G(r_0,\theta_0)\approx f(u_0)\big(1-\kappa(u_0)z_0^2\big)$, i.e., the near-field taper loss is negligible when $r_0\gg R/K$, and it grows quadratically as the UE gets closer to the array.

\begin{proposition}\label{prop:BD}
When $z_0\lesssim z_1$ and $r_0<r_{\mathrm{DF}}$, the maximum gain is at
\begin{equation}\label{eq:rpk}
r_{\mathrm{pk}}\approx r_0\left(1+\frac{90\kappa(u_0)}{K^2}\right),
\end{equation}
and the beam depth of the array-of-subarray architecture satisfies
\begin{equation}\label{eq:BDratio}
\frac{\mathrm{BD}_{\mathrm{AoSA}}}{\mathrm{BD}_{\mathrm{FD}}}\approx1+\frac{c(\xi_0)}{3\sigma\beta^2}\left(\frac{1+x^2}{1-x^2}-g\,(1-x^2)\right),
\end{equation}
where $x=r_0/r_{\mathrm{DF}}$, and $g\approx0.738$ and $\sigma\approx0.415$ are constants defined in the proof. When $r_0\ll r_{\mathrm{DF}}$, \eqref{eq:BDratio} simplifies to
\begin{equation}\label{eq:BDapprox}
\frac{\mathrm{BD}_{\mathrm{AoSA}}}{\mathrm{BD}_{\mathrm{FD}}}\approx1+18\kappa(u_0)\,\frac{\xi_0^2/5+6.3}{K^2}.
\end{equation}
\end{proposition}

\begin{IEEEproof}
Let $a=\pi^2\kappa(u_0)/K^2$ and $b=\beta^2$.
Taking the logarithm of \eqref{eq:Gtaper} and
retaining the first-order term in $a$, we obtain
\begin{equation}\label{eq:loggain}
\ln G \approx \ln f(u_0)+\ln|H(\Delta)|
-a\xi^2g(\Delta).
\end{equation}

\emph{Focal shift:}
A second-order Taylor expansion around $\Delta=0$
gives $\ln|H(\Delta)|\approx-\pi^2\Delta^2/90$.
Using $g(0)=1$, the logarithmic gain around the
peak becomes
\begin{equation}
\ln G\approx\ln f(u_0)
-\frac{\pi^2(\xi_0-\xi)^2}{90}
-a\xi^2.
\end{equation}
Setting its derivative with respect to $\xi$
to zero yields
\begin{equation}
\xi_{\mathrm{pk}}\approx
\frac{\xi_0}{1+90\kappa(u_0)/K^2}.
\end{equation}
Using $r_{\mathrm{pk}}=R/\xi_{\mathrm{pk}}$
gives \eqref{eq:rpk}. Moreover, to first order
in $a$, the peak gain satisfies
\begin{equation}
\ln G_{\mathrm{pk}}
\approx\ln f(u_0)-a\xi_0^2.
\end{equation}

\emph{3\,dB points:}
By imposing the half-power condition
$\ln G=\ln G_{\mathrm{pk}}-\frac{1}{2}\ln 2$
in \eqref{eq:loggain}, we obtain
\begin{equation}\label{eq:halfpower}
\ln|H(\Delta)|+\frac{\ln 2}{2}
\approx a\big(\xi^2g(\Delta)-\xi_0^2\big).
\end{equation}
We express the perturbed 3\,dB points as
$\xi_\pm=\xi_0\pm(b+\delta_\pm)$,
where $\delta_\pm$ are small signed perturbations
of the fully digital 3\,dB points.
Since $|H(\Delta)|$ is even and
$|H(b)|=1/\sqrt{2}$, a first-order Taylor
expansion gives
\begin{equation}
\ln|H(b+\delta_\pm)|+\frac{\ln 2}{2}
\approx-\sigma\delta_\pm,
\end{equation}
where
$\sigma=-\frac{d}{dt}\ln|H(t)|\big|_{t=b}$.
Evaluating the right-hand side of
\eqref{eq:halfpower} at the unperturbed points
$\xi_0\pm b$ and using the evenness of
$g(\Delta)$, we obtain
\begin{equation}
\delta_\pm\approx\frac{a}{\sigma}
\left(\xi_0^2-g(\xi_0\pm b)^2\right),
\end{equation}
where $g=g(b)$. Since $x=b/\xi_0$ and
$a\xi_0^2=c(\xi_0)/3$, this reduces to
\begin{equation}\label{eq:3dB}
\delta_\pm\approx
\frac{c(\xi_0)}{3\sigma}
\left(1-g(1\pm x)^2\right).
\end{equation}

\emph{Beam depth:}
Using $r=R/\xi$ and expanding the beam depth
to first order in $\delta_\pm$ gives
\begin{align}
\mathrm{BD}_{\mathrm{AoSA}}
&=\frac{R}{\xi_0-b-\delta_-}
-\frac{R}{\xi_0+b+\delta_+}\notag\\
&\approx\mathrm{BD}_{\mathrm{FD}}
+\frac{R\delta_-}{(\xi_0-b)^2}
+\frac{R\delta_+}{(\xi_0+b)^2}.
\end{align}
Dividing by
$\mathrm{BD}_{\mathrm{FD}}=2Rb/(\xi_0^2-b^2)$
and substituting \eqref{eq:3dB} yields
\begin{align}
\frac{\mathrm{BD}_{\mathrm{AoSA}}}
{\mathrm{BD}_{\mathrm{FD}}}
&\approx1+\frac{1}{2b}
\left(
\delta_-\frac{1+x}{1-x}
+\delta_+\frac{1-x}{1+x}
\right)\notag\\
&=1+\frac{c(\xi_0)}{3\sigma b}
\left(\frac{1+x^2}{1-x^2}
-g(1-x^2)\right),
\end{align}
which proves \eqref{eq:BDratio}.

Finally, for $x\ll1$, using
$(1+x^2)/(1-x^2)\approx1+2x^2$ gives
\begin{equation}
\frac{\mathrm{BD}_{\mathrm{AoSA}}}
{\mathrm{BD}_{\mathrm{FD}}}
\approx1+\frac{\pi^2\kappa(u_0)}{\sigma K^2}
\left(
\frac{1-g}{b}\xi_0^2+(2+g)b
\right).
\end{equation}
Evaluating the constants numerically gives
$b\approx1.738$, $g\approx0.738$, and
$\sigma\approx0.415$, from which
\eqref{eq:BDapprox} follows.
\end{IEEEproof}

Proposition~\ref{prop:BD} shows that the beam depth
inflation decreases as $1/K^2$. The two terms in
\eqref{eq:BDapprox} capture the combined effects of
beam broadening and the shift of the 3\,dB region,
with the beam depth inflation becoming more
pronounced at shorter focal distances.
Both the focal shift and the beam depth inflation
are proportional to $\kappa(u_0)$.

\section{Numerical Results}\label{sec:numerical}

In this section, we verify the analytical results using the 
exact spherical-wave model and investigate the number of RF 
chains required to preserve the beamfocusing performance of 
the fully digital architecture. We consider a ULA with 
half-wavelength spacing at 7.5\,GHz in the upper mid-band 
and, unless otherwise stated, $N=256$ and a broadside UE.

\begin{figure}[t]
\centering
\includegraphics[width=\columnwidth]{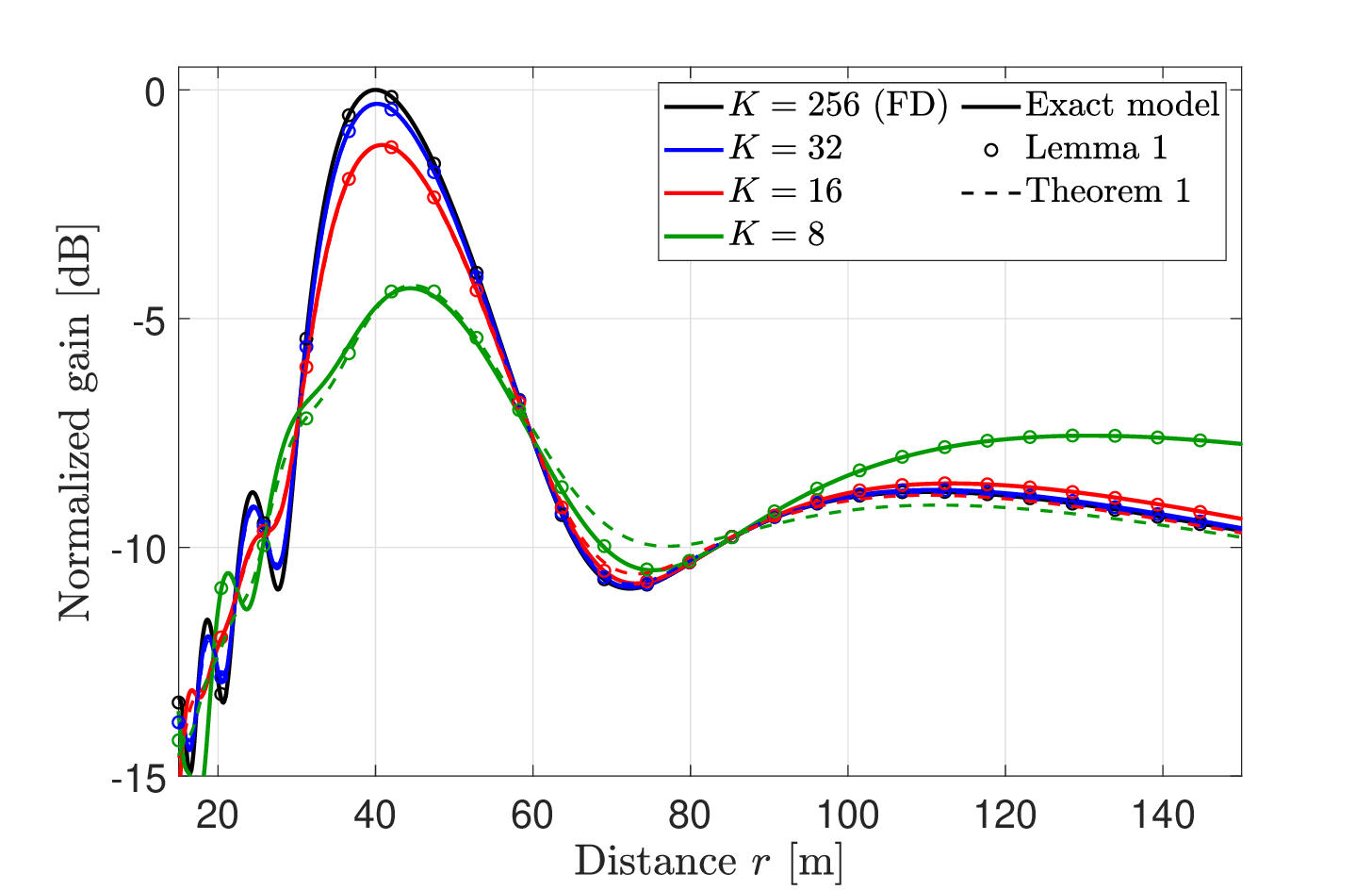}
\vspace{-8mm}
\caption{Normalized gain along the focal direction versus 
the distance for $N=256$, $r_0=40$\,m, and $\theta_0=0$.}
\label{fig:gain}
\vspace{-6mm}
\end{figure}

Fig.~\ref{fig:gain} shows the normalized gain along the 
focal direction for $r_0=40$\,m. The approximation in 
Lemma~\ref{lem:gain} agrees well with the exact spherical-wave 
model, while the integral approximation in 
Theorem~\ref{thm:universal} is accurate for $K\geq16$.
With $K=32$ RF chains, the focal gain loss is only 
0.31\,dB, in agreement with Proposition~\ref{prop:loss}.
Reducing the number of RF chains to $K=16$ increases 
the loss to 1.2\,dB and shifts the maximum gain point 
from 40\,m to 40.8\,m, as predicted by 
Proposition~\ref{prop:BD}. For $K=8$, the focal gain 
loss increases to 4.8\,dB since the UE is outside 
the main lobe of the edge subarrays. These results 
demonstrate that a sufficiently large number of RF 
chains is needed not only to maintain the focal gain 
but also to preserve the location and spatial extent 
of the focal region.

\begin{figure}[t]
\centering
\includegraphics[width=\columnwidth]{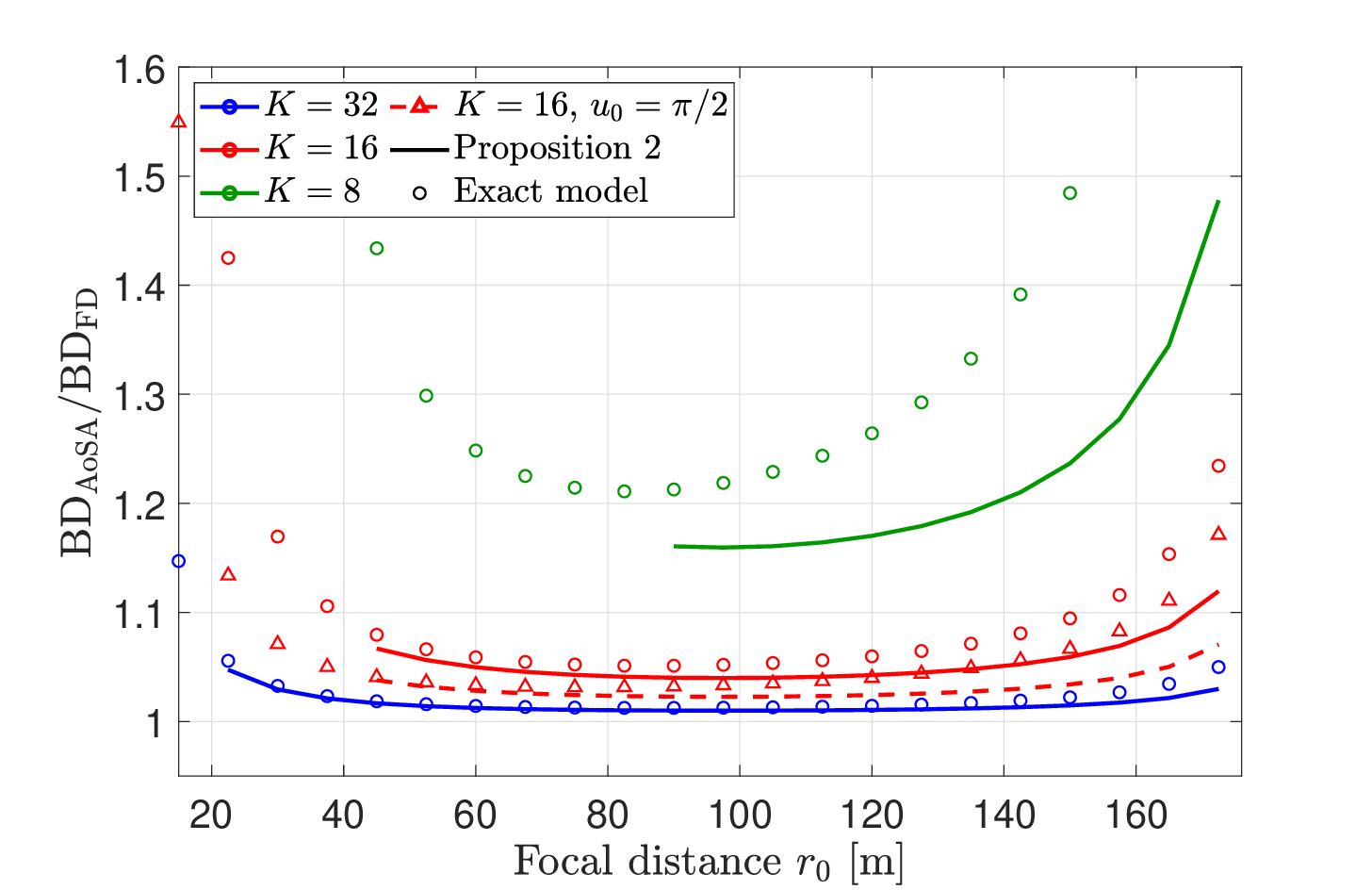}
\vspace{-8mm}
\caption{Beam depth of the array-of-subarray architecture 
normalized by that of the fully digital architecture 
versus the focal distance for $N=256$. The analytical 
results are shown where the focal gain loss is below 
1\,dB.}
\label{fig:bd}
\vspace{-4mm}
\end{figure}

Fig.~\ref{fig:bd} shows the beam depth of the 
array-of-subarray architecture normalized by that 
of the fully digital architecture as a function 
of the focal distance. Proposition~\ref{prop:BD} 
accurately characterizes the beam depth inflation 
when the focal gain loss is small and the focal 
distance is sufficiently below $r_{\mathrm{DF}}$.
For $K=32$, the beam depth inflation is only 1.3\% 
at $r_0=75$\,m, whereas it increases to 5.2\% and 
21\% for $K=16$ and $K=8$, respectively. For 
$K=16$, reducing the focal distance to 45\,m 
increases the beam depth inflation to 8\%.
These observations are consistent with 
\eqref{eq:BDapprox}, which reveals that the beam 
depth inflation decreases quadratically with the 
number of RF chains and becomes more pronounced 
at short focal distances. For an off-broadside 
UE with $u_0=\pi/2$ (i.e., $\theta_0\approx3.6^\circ$ 
for $K=16$), the beam depth inflation is reduced 
to 3.1\% at $r_0=75$\,m, owing to the smaller 
value of $\kappa(u_0)$.

\begin{figure}[t]
\centering
\includegraphics[width=\columnwidth]{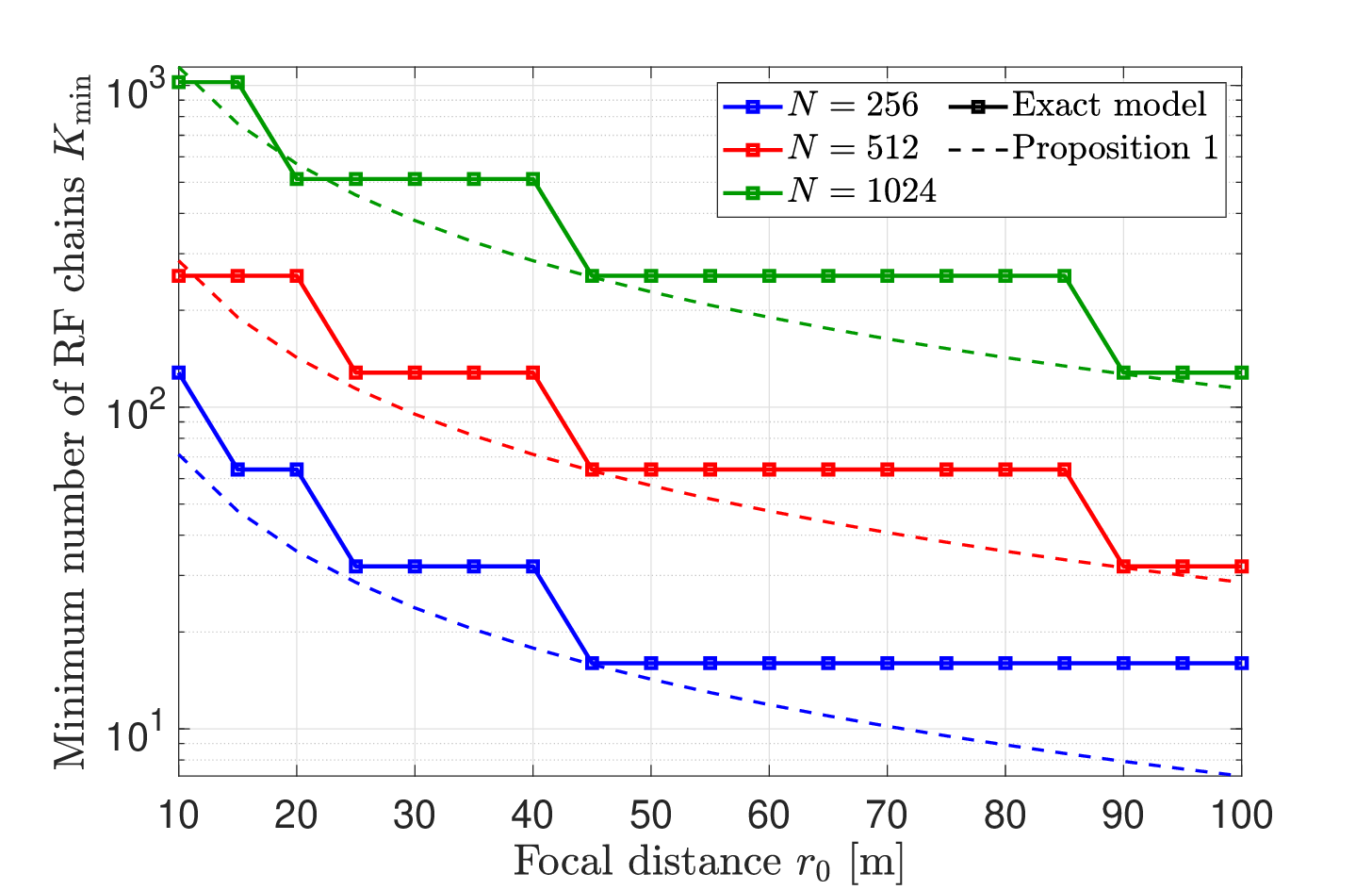}
\vspace{-8mm}
\caption{Minimum number of RF chains required to 
satisfy the focal gain loss and beam depth inflation 
requirements versus the focal distance for different 
array sizes ($\theta_0=0$).}
\label{fig:Kmin}
\vspace{-6mm}
\end{figure}

Finally, we investigate how many RF chains are needed to preserve the beamfocusing performance of the fully digital architecture. For each focal distance, we use the exact spherical-wave model to find the minimum number of RF chains $K_{\min}$ that satisfies two requirements: the normalized gain at the focal point is at most $L$\,dB below that of the fully digital array, and the beam depth is at most a factor $1+\delta$ larger than that of the fully digital array. Since the subarrays must have equal sizes, $K$ is searched among the divisors of $N$.

Fig.~\ref{fig:Kmin} shows the minimum number of 
RF chains for $L=1$\,dB and $\delta=0.1$ for 
different array sizes. The required number of RF 
chains increases as the focal distance decreases 
or the array aperture increases. This behavior 
can be explained by Proposition~\ref{prop:loss}, 
which shows that the broadside focal gain depends 
on $K$ and $r_0$ through $z_0=\pi R/(Kr_0)$. 
Consequently, maintaining a given focal gain loss 
requires $K$ to scale proportionally to $R/r_0$.
The same scaling behavior follows from 
\eqref{eq:BDapprox} for a given beam depth 
inflation when $r_0\ll r_{\mathrm{DF}}$. 
Since $R=D^2/(2\lambda)$ at broadside, both 
requirements lead to a quadratic scaling with 
the array aperture and an inverse scaling with 
the focal distance in this regime. For arrays 
with half-wavelength spacing, the required 
fraction of RF chains, $K/N$, therefore increases 
approximately linearly with the number of antenna 
elements at a fixed focal distance and wavelength.

Overall, the results demonstrate that near-field 
beamfocusing can be achieved with substantially 
fewer RF chains than antenna elements. However, 
the achievable reduction in the number of RF 
chains depends strongly on the array aperture 
and the intended focal distance.

\section{Conclusions}

In this paper, we have analyzed the near-field beam depth of array-of-subarray architectures, where the elements of each subarray radiate identical signals. We have shown that sharing an RF chain introduces a sinc taper over the aperture, which causes a focal gain loss, shifts the focal point away from the array, and broadens the 3\,dB focal region. Then, we have derived RF chain scaling laws, which show that the required number of RF chains grows with the square of the aperture and decreases inversely with the focal distance. The numerical results verify that only 12.5\% of the RF chains of a 256-element array at 7.5\,GHz are sufficient for focusing at 40\,m with at most 1\,dB gain loss and 10\% beam depth inflation. However, the angular range is limited by the static broadside beams of the subarrays. We are planning to extend the analysis to planar arrays, grating focal spots, and subarrays with a fixed tilt toward a given angular sector.

\end{document}